\documentclass[11pt]{article}
\usepackage[margin=1in]{geometry}
\usepackage[T1]{fontenc}
\usepackage[utf8]{inputenc}
\usepackage{lmodern}
\usepackage{microtype}
\usepackage{amsmath,amssymb}
\usepackage{graphicx}
\usepackage{xcolor}
\usepackage{booktabs}
\usepackage{float}
\usepackage[font=small,labelfont=bf]{caption}
\usepackage[numbers,sort&compress]{natbib}
\usepackage{url}
\usepackage[hidelinks]{hyperref}

\title{The Surface-Similarity Bias in Mind and Machine:\\ A Two-Stage Test of Analogical Retrieval in Criminal Intelligence Reports}
\author{Fabiano C. Rocha\\
\normalsize College of Computing, Georgia Institute of Technology, Atlanta, GA, USA\\
\normalsize \texttt{frocha7@gatech.edu}}
\date{}

\begin{document}
\maketitle

\begin{abstract}
\noindent Vast intelligence archives make analogical recall a hard problem for both humans and machines. Humans tend to retrieve cases by superficial features instead of relational structures like \emph{modus operandi} (MO). This paper presents a two-stage pipeline, modeled on MAC/FAC, over a synthetic criminal intelligence corpus, and tests whether machines perpetuate that human bias and whether LLMs can recover structural matches. Embedding search retrieves 20 candidates, and a local LLM re-ranks them by shared MO steps. Each of 10 target reports has planted surface and structural matches, so ranks are checked against known answers. At stage 1, surface matches outranked structural ones in all 10 targets, and 2 structural matches never reached the LLM. Stage 2 placed 7 of the remaining 8 in the top 7 shown to the analyst; embedding search alone would have placed only 3 of 10 there. An analogy lost at retrieval cannot be rescued later; therefore, tools that retrieve cases by embedding search, including retrieval-augmented generation (RAG) systems, should not rely solely on this technique. 
\end{abstract}

\noindent\textbf{Keywords:} intelligence analysis, analogical retrieval, distributed cognition, embedding retrieval, LLMs, retrieval-augmented generation (RAG), structural re-ranking

\section{Introduction}
\label{sec:intro}

In intelligence units, analysts starting on a case default to memory to retrieve relevant information from thousands of existing reports. According to Heuer, a former CIA officer, what they are able to retrieve shapes the analysis \cite[p.~17]{heuer1999}. Analysts with more analogues at their disposal have a better chance of finding the correct one \cite[p.~40]{heuer1999}. In Hutchins's terms, archive, analyst, and a search tool for this domain form one distributed cognition system, where the system as a whole does the recalling \cite{hutchins1995}. The analyst's task shifts from remembering cases to selecting the best matches. This paper proposes a memory model that could serve such a system, and tests it on a synthetic archive.

Retrieving information from a past case to find matches is hard \cite[p.~80]{thagard2005} because analysts have to consider vast archives, including reports that they never wrote or read, and memory can blur important details (a car brand, an elicitation technique). Matching can happen on two dimensions. \emph{Surface} refers to shared entities like names, places, and artifacts. \emph{Structure} refers to shared relations, like \emph{modus operandi} (MO), a set of parallel or sequential steps needed to accomplish a goal or crime. Three match types are thus considered here \cite[p.~527]{gentner1993}, \cite{forbus1995}:
\begin{itemize}
\item \textbf{Literal similarity (LS)}: surface and structure.
\item \textbf{True analogy (TA)}: structure only; Gentner calls it ``analogy'' (AN).
\item \textbf{Mere appearance (MA)}: surface only, which maps to Gentner's surface-similarity match (SS).
\end{itemize}

Experiments by Gentner et al.\ show that people \emph{retrieve} by surface, but use structure to \emph{judge} soundness (how well one case's inferences apply to the other), ``a dissociation between the matches people get from memory and the matches they want'' \cite[p.~560]{gentner1993}. This finding, the \emph{surface-similarity bias} of human retrieval, is supported by a later study showing that surface matches are recalled more, even when the cases were well known to the participants \cite[p.~775]{minervino2025}. MAC/FAC (``Many are called but few are chosen'') models this process in two stages: an inexpensive nonstructural filter for retrieval, then a structural check to cull and re-rank results \cite[pp.~142, 148]{forbus1995}. MAC counts relations (e.g., ownership, marriage), but ignores how they connect (e.g., who owns what, or who forms a couple) \cite[pp.~162--164]{forbus1995}. FAC then checks whether the candidate's relations connect the same way as the new case's \cite{forbus1995}.

\begin{figure}[t]
\centering
\includegraphics[width=0.56\textwidth]{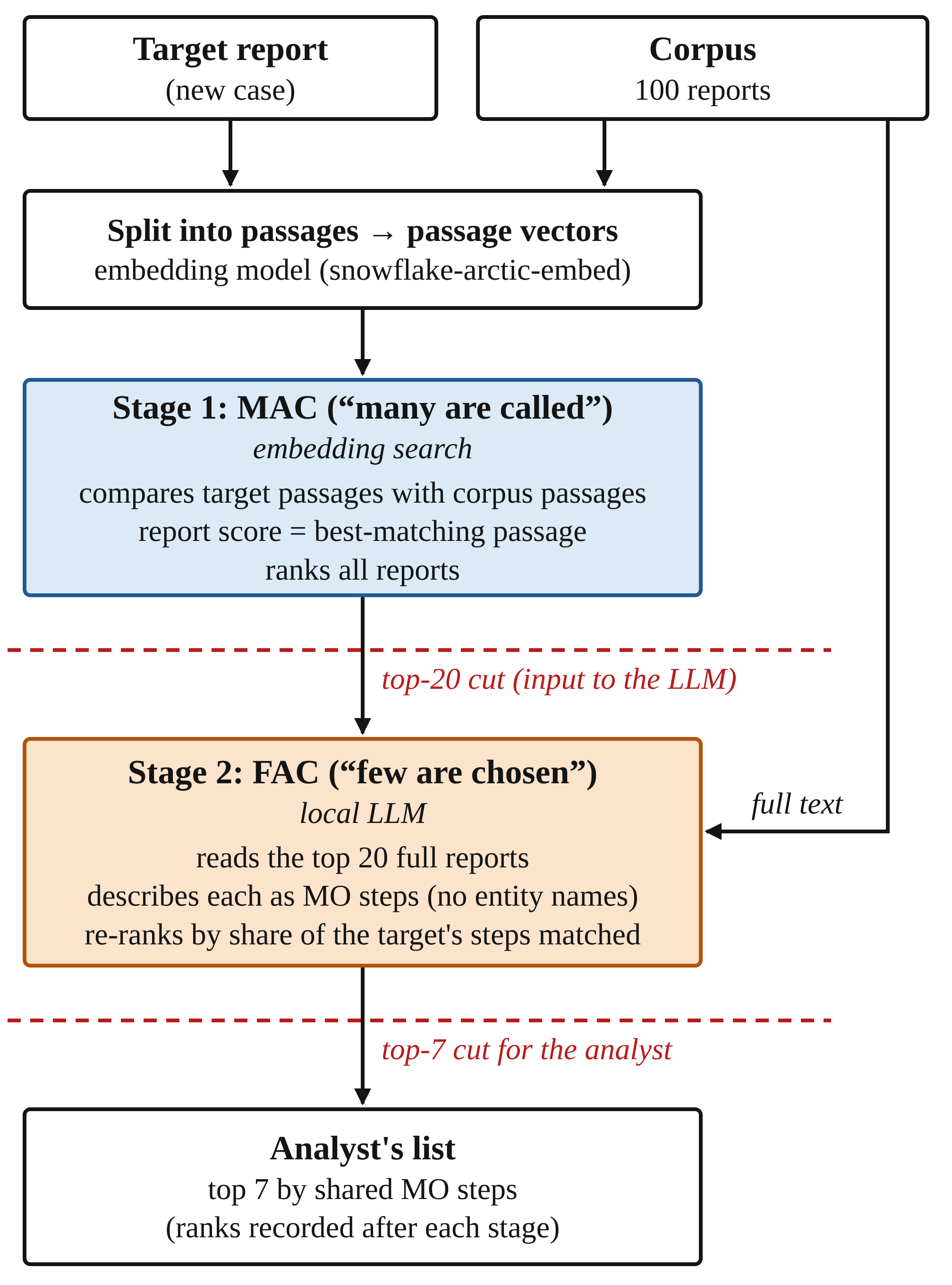}
\caption{Two-stage pipeline: MAC in stage 1, FAC in stage 2. Stage 1 passes the top 20 to the LLM; the analyst sees the top 7.}
\label{fig:pipeline}
\end{figure}

The proposed search tool splits each report into passages, which are stored as embeddings (vectors that group passages with similar meanings close together). This idea is derived from Latent Semantic Analysis (LSA), a theory that postulates that meaning is learned from how words are used together \cite[p.~211]{landauer1997}. A benchmark of short stories shows that sentence-embedding similarity rises with shared entities (surface) and with shared relations, but fails on the analogy score (shared relations without shared entities) \cite[p.~6]{jiayang2023}. The embedding search should therefore act like MAC (stage 1), and a large language model (LLM) re-ranker would act like FAC (stage 2; Fig.~\ref{fig:pipeline}), since LLMs can solve analogy problems when both cases are in their context \cite[p.~1533]{webb2023}.

The research question is: \emph{Does embedding-based retrieval over criminal intelligence reports reproduce the surface-similarity bias of human analogical retrieval, and can an LLM-based structural evaluation stage recover relational matches that surface retrieval misses?} Two predictions were made:
\begin{enumerate}
\item At stage 1, the MA (surface) ranks above the TA (analogy) \cite{gentner1993,jiayang2023}.
\item At stage 2, the order flips, and shared MO steps (structure) govern the top matches.
\end{enumerate}

Testing them matters: if the human bias is copied by machines, a memory aid would only reinforce the analyst's weakness. Worse, it would do so silently, with no indication that relevant cases were being missed. A failure at each stage would carry a different meaning. At stage 1, Thagard notes that connectionist networks, like the embedding model used here, have trouble with relations \cite[p.~116]{thagard2005}, which fits the prediction, but also that vectors can encode them \cite[p.~117]{thagard2005}; a TA win at stage 1 would support this second view. At stage 2, a TA that never arrives is lost before the LLM sees it, while a TA that arrives and still loses means the LLM never recognized the shared MO steps. In both failures, relevant insights remain hidden.

LLM analogy tests mostly give the model both the new and the existing cases at once and test only \emph{mapping} (how the parts of the two cases align) \cite{webb2023}, with exceptions such as AnaloBench \cite{ye2024}, but a miss in \emph{retrieval} (finding the matching case in an archive) cannot be undone. This study therefore focuses on retrieval, using three components: a synthetic corpus of connected reports, with planted matches to allow evaluation; the two-stage pipeline; and a control re-ranker that rates each pair of full reports from 1 to 5, as people did in \cite{gentner1993}. Pipeline results are compared qualitatively with published human findings \cite{gentner1993,minervino2025}, with no human participation.

\section{Related Work}
\label{sec:related}

\textbf{LLMs and analogies between stories.} Two benchmarks test LLMs on analogies between stories. In ARN, the model chooses which of two stories is analogous to a third. When a true analogy, with little in common at the surface level, competed with a story that shared only surface details, the models tested were correct on average 33.9\% of the time without receiving any examples, below the 50\% expected by chance  \cite[p.~1072]{sourati2024}. That contrast resembles the TA-versus-MA contrast in this study, but there the model is already given both candidates, so retrieval remains untested. AnaloBench, however, does test retrieval: the model must locate the analogous stories in a bank of roughly 200 samples, all of them placed in its context. With stories 10 and 30 sentences long, the two models tested performed close to random selection  \cite[pp.~13061, 13067]{ye2024}. Neither benchmark separates retrieval from judgment, so an error cannot be traced to one or the other, but the two-stage design used here makes that possible.

\textbf{Limits of embedding-based retrieval.} Weller et al.\ show that the size of an embedding limits which sets of documents a search can return, and that state-of-the-art models fail on a simple dataset built to expose that limit. Among them is a more recent version of the model family used in this study \cite[pp.~1, 7--8]{weller2026}. However, the failure studied here is of a different kind: a TA ranks low when it shares the method with the target but shares no surface details with it. Both cases point to the first stage as the part that needs to be improved. It is already well known in information retrieval that a re-ranker cannot recover what the first stage throws out. What matters here is which cases get discarded, and the fact that the analyst never sees that omission.

\textbf{Crime linkage.} Research in police and forensic psychology also compares crimes by behavior, in order to identify those committed by the \textit{same offender}  \cite[pp.~169, 171]{davies2019}.  Bennell and Canter tested the use of MO to link 86 already-solved burglaries of commercial premises, and concluded that the distance between locations predicted the links more accurately than the target type, the method of entry, or the goods taken \cite[p.~160]{bennell2002}. While crime linkage asks whether two crimes share an offender, this study asks whether they share a method, even when the people, the place and the type of crime differ.

\textbf{Intelligence analysis.} Mandel and Tetlock argue that judgment-support techniques for analysts, including those proposed by Heuer, were adopted without systematic testing \cite[pp.~1--2]{mandel2018}. The same caution applies to search tools. This study follows their recommendation and tests the tool before real use.  Each target in the corpus has planted counterparts (one LS, one TA and one MA; Section~\ref{sec:corpus}), so the reports the tool should find are known in advance, making it possible to measure whether it finds them and at what rank.

\section{Model Design and Evaluation}
\label{sec:design}

The search tool is the two-stage MAC/FAC pipeline (Fig.~\ref{fig:pipeline}). Its input is a single new report (the target report), which is compared against an archive with all other reports. Its output is a list of at most 7 reports, ordered by structural similarity (here, shared MO steps).

\subsection{Corpus}
\label{sec:corpus}

To avoid confidentiality issues, a corpus of 100 synthetic criminal intelligence reports was built. The author manually created a taxonomy of crimes, actors, and relationships based on domain knowledge, to keep the generated cases from reading like crime fiction. Claude drafted one outline per report (entities and MO steps), and the author reviewed the outlines. Claude then wrote each full report from its outline, and automated checks were used to enforce design rules (e.g., a TA shares no entities with its target) on all 100 reports. The author then read three full sets of interconnected reports (a target and its LS, TA and MA). As a precaution, a few details were made generic by hand, since they were believable enough to be read as actual data (Appendix~\ref{app:rules}). Since a different model is used in stage 2, a high score cannot be attributed to the LLM recognizing its own wording.

The corpus contains 10 targets, each with one planted LS, TA and MA match. These are recorded in the outlines, allowing ranks to be checked against known answers. One set, reproduced in full in the ancillary file \texttt{anc/sample-reports.txt}, is built around a terrorist recruitment case:
\begin{itemize}
\item \textbf{Target}: a foreign recruiter finds a lonely and distressed teenager, builds trust through attention and gifts, tests him with simple tasks (buy a SIM card), then gives him an actual mission (acquire weapons).
\item \textbf{LS} (shared steps and entities): an earlier teenager, groomed the same way by the same recruiter.
\item \textbf{TA} (same steps, no shared entities): a woman seduces a lonely widower at a social event, asks for small favors at his job in the vehicle registry, then a man she calls her cousin has him register vehicles under fake owners.
\item \textbf{MA} (same surface): an isolated teenager, seeking an extremist group, buys a prepaid ``chip'' (paraphrasing the target's ``SIM card''), collects propaganda, and photographs a place of worship. He ends up being scammed instead of recruited.
\end{itemize}

The remaining 60 reports make the search harder, mirroring what happens in real, large archives. Five \emph{probes} share an identifier (e.g., a phone number or plate) with a target, but describe different MOs. They carry identity links to the target's case, not analogies, and test whether stage 2 drops those links. The other 55 reports are \emph{distractors} that describe unrelated situations, but 21 of them (\emph{hard negatives}) share entities with a target on purpose (e.g., same person, different case).

\subsection{Pipeline}
\label{sec:pipeline}

\begin{figure}[t]
\centering
\includegraphics[width=0.54\textwidth]{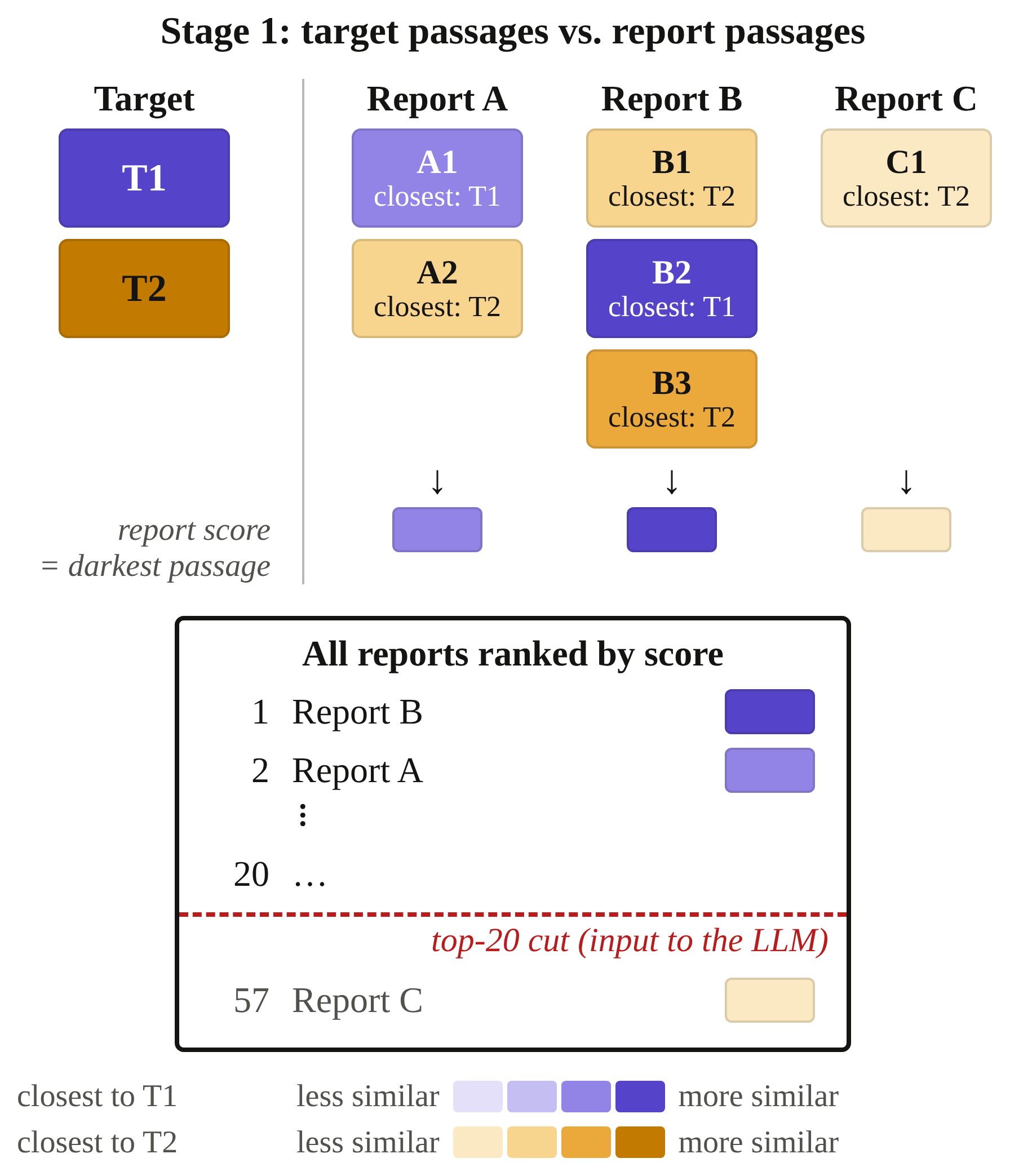}
\caption{Stage 1 scoring: a report's score is its darkest passage (darker colors indicate higher similarity to a target passage); only the top 20 reports reach stage 2.}
\label{fig:passages}
\end{figure}

In stage 1, full reports with headers are split into passages of up to 450 tokens that are fed into an embedding model (\texttt{snowflake-arctic-embed}). Each target passage is compared with each candidate passage from the archive, and each candidate report is scored by its best-matching passage (Fig.~\ref{fig:passages}). The pipeline returns reports, not passages, because the analyst reads whole cases, ground truth is set per report, and one long report could take several of the 20 places. There is no similarity threshold: TAs share no entities with their target, so a threshold could cut them before stage 2.

The pipeline makes two cuts. The top 20 reports go from stage 1 to the LLM, a limit that works well for LLM re-ranking, when the first stage ranks most relevant items near the top \cite[Sec.~5.2]{meng2024}, and allows broader recall. This number was fixed before the experiment was run. The cut to 7 happens only after stage 2, because that is the list that reaches the reader.

Stage 2, the step-based re-ranker, has two steps. In step A, the LLM reads each full report alone and extracts 3--6 MO steps in generic language (e.g., ``courier'' for a person transporting items). Entity names are removed because surface similarity can also steer language models: in an experiment, they often chose a story with similar nouns over the true analogy \cite[p.~7]{jiayang2023}. In step B, for each target step, the LLM selects the candidate step that clearly does the same job (same part in the scheme, same action), or ``none'': a cocaine courier matches a heroin courier (same job, different goods). Position in the case does not matter, since MO steps can run in parallel.

Step A's generic language favors \emph{recall}, and step B's strict rule favors \emph{precision}. A script, not the model, scores each report as matched target steps divided by target steps, so every score can be checked against the planted answers. The 20 reports are sorted by this structural score, and the top 7 are sent to the analyst (the stage 1 score is the tie-breaker). Unlike in FAC \cite{forbus1995}, links between steps are not scored. In a pilot on two targets, the LLM drew the same method as a chain in one report and as a star in another, so link matches measured how the LLM drew the steps, not the method itself (Section~\ref{sec:limits}).

These design choices are informed by cognitive science. As in MAC/FAC, a cheap filter favors recall by selecting a wide range of 20 reports (``many are called''), and the more costly LLM stage favors precision by selecting the 7 best (``few are chosen'') \cite{forbus1995}. The pipeline also follows Gentner's mapping rule, ``relations must match, objects and functions must correspond, and attributes are ignored'' \cite[p.~209]{gentner1989}: it matches steps and uses corresponding roles, while names and details are ignored. The final list is sized for the analyst's memory, not the model's: Thagard, citing Miller, reaffirms that short-term memory is ``limited to around seven items'' \cite[p.~6]{thagard2005}. Finally, as in distributed cognition, the pipeline retrieves and ranks, but the judgment and decision belong to the analyst working on the case \cite{hutchins1995}.

The pipeline was implemented in Python 3.12, with code written by Claude from the author's design. Embedding and generative models run locally through Ollama, and stage 2 uses Qwen3.8 27B (Appendix~\ref{app:platforms}). A local setup with an open-weight LLM was chosen for three reasons. The first is cost: each full run generates hundreds of inference calls, and the total number of runs was initially unknown. The second is control: results depend on the build, and a local one cannot change unnoticed. The third is confidentiality: real reports should always be processed on-premise, so this choice also facilitates a professional implementation.

\subsection{Control Re-Ranker}
\label{sec:control}

Stage 2 needs a control because its first step removes entity names, which makes a TA win partly expected by design. The control, a \emph{holistic re-ranker}, feeds the full reports to the same LLM, with names and without steps. It uses the instructions from \cite[p.~540]{gentner1993}, which avoid biasing against surface similarity (can one report predict the other?). Section~\ref{sec:results} reports its effect on TA rank and compares its ratings with people's.

\subsection{Evaluation}
\label{sec:evaluation}

Every measure is evaluated against the planted labels, on each target and stage, and the LLM does not grade results or see the labels. The measures are the LS, TA and MA ranks at each stage, the probe ranks at each stage, and whether the TA makes the cut at each stage (Fig.~\ref{fig:pipeline}). Prediction 1 (MA $>$ TA) holds if the MA ranks above the TA at stage 1. Prediction 2 (TA $>$ MA) holds if the TA ranks above the MA at stage 2 and makes the top 7 cut (score $>0$).

The stage 1 order is compared with the human retrieval bias \cite{gentner1993,minervino2025}, and the control's ratings with people's ratings \cite[p.~541]{gentner1993}. Two robustness checks were run: scoring each report by the mean of its passage scores instead of the best one, and a second run with a second build of the same LLM (Appendix~\ref{app:platforms}). With only 10 targets, results are descriptive (no statistical claims). Blinding and metrics are detailed in Appendices~\ref{app:blinding} and~\ref{app:metrics}.

\section{Results}
\label{sec:results}

\begin{figure}[t]
\centering
\includegraphics[width=0.6\textwidth]{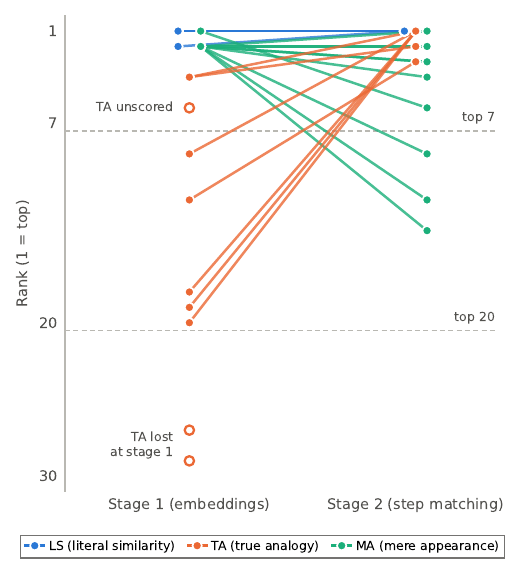}
\caption{How rank shifts across stages, per match type. Stage 1 considered 99 reports, while stage 2 ranks out of the 20 kept. Hollow points indicate matches lost at stage 1 or left unranked. See Fig.~\ref{fig:rankshift-panels} for the per-type chart with counts.}
\label{fig:rankshift}
\end{figure}

The results support prediction 1. At stage 1, the MA outranked the TA in all 10 targets, with the LS in the top 2 (Fig.~\ref{fig:rankshift}, Table~\ref{tab:ranks}). TAs ranked between 4th and 29th, and 2 of 10 never reached the LLM because they missed the top-20 cutoff. People show the same order when recalling short stories \cite[p.~558]{gentner1993}, and Minervino and Trench \cite{minervino2025} found MA $>$ TA for movies and news. With the mean passage score, the MA still beat the TA in all targets, but only 5 TAs reached the LLM, instead of 8 (Table~\ref{tab:meanbest}). No TA won at stage 1, so the view that vectors can encode relations finds no support here (Section~\ref{sec:intro}). In this setup, stage 1 effectively acted like MAC's cheap nonstructural filter.

\begin{table}[t]
\centering
\caption{Rank of each planted match per target report: stage 1 (out of 99) $\rightarrow$ stage 2 (out of the 20 kept).}
\label{tab:ranks}
\small
\begin{tabular}{@{}l c c c@{}}
\toprule
Target report (crime) & LS & TA & MA \\
\midrule
Recruiting (terrorism) & 1 $\rightarrow$ 1= & 19 $\rightarrow$ 1= & 2 $\rightarrow$ 9= out \\
Reconnaissance (terrorism) & 1 $\rightarrow$ 1 & 27 \dag & 2 $\rightarrow$ 4= \\
Ponzi scheme & 2 $\rightarrow$ 1 & 29 \dag & 1 $\rightarrow$ 6= \\
Fintech laundering & 1 $\rightarrow$ 1= & 4 $\rightarrow$ 1= & 2 $\rightarrow$ 3 \\
Bid rigging & 1 $\rightarrow$ 1 & 4 $\rightarrow$ 2 & 2 $\rightarrow$ 12= out \\
Police leak & 1 $\rightarrow$ 1= & 18 $\rightarrow$ 1= & 2 $\rightarrow$ 1= \\
Drug courier & 1 $\rightarrow$ 1= & 20 $\rightarrow$ 1= & 2 $\rightarrow$ 3= \\
Illegal gold mining & 1 $\rightarrow$ 1= & 9 $\rightarrow$ 1= & 2 $\rightarrow$ 14= out \\
Cyber fraud & 1 $\rightarrow$ 1 & 12 $\rightarrow$ 3 & 2 $\rightarrow$ 2 \\
Bank robbery & 1 $\rightarrow$ 1 & 6 \ddag & 2 $\rightarrow$ 2= \\
\bottomrule
\end{tabular}

\smallskip
{\footnotesize ``='' = shared rank (same score). ``out'' = not in the final list of 7.\\ \dag{} = lost at stage 1 (not passed on). \ddag{} = not scored (failed the format check).\par}
\end{table}

Stage 2 put the TA in the analyst's top 7 in 7 of the 8 targets where it reached stage 2. Overall, 7 of 10 TAs made the top 7, versus 3 of 10 with stage 1 alone. The 7 scored TAs rose from 4th--20th to the top 3, the LS ranked first in all 10 targets, and the MA spread out and left the list in 3 (Fig.~\ref{fig:rankshift}, Table~\ref{tab:ranks}). Prediction 2 holds in 5 of 8 targets, where the TA outscored the MA and made the top 7. The remaining 3 were a tie (TA = MA), a win for the MA, and an unscored TA, due to a format failure (step B gave one target step two answers).

To illustrate, in the recruitment set, the woman courting the widower shares 4 of 5 steps with the target, and her case rose to a shared first place. The scammed teenager (the MA) scored 0, as expected given its different MO.

Of the 5 probes, 4 reached stage 2. None matched more than one step, indicating that identity links are correctly ignored by the step score. Still, 2 made the list because few reports scored higher. The fifth, linked only by a partial aircraft tail number, was lost at stage 1.

\begin{table}[t]
\centering
\caption{Mean soundness rating (1--5) per planted type: holistic re-ranker (10 targets) vs.\ people \cite[p.~541]{gentner1993}.}
\label{tab:holistic}
\small
\begin{tabular}{@{}l c c c@{}}
\toprule
Rater & LS & TA & MA \\
\midrule
Holistic re-ranker & 4.7 & 4.0 & 2.6 \\
People (Exp.~2) & 4.41 & 4.16 & 2.70 \\
\bottomrule
\end{tabular}
\end{table}

With names visible and steps omitted, the holistic re-ranker also rated TAs above MAs, in 5 of the same 8 targets, and its top 7 kept TAs in 6 out of 8. The mean ratings follow the same order as people's and land close to their values (Table~\ref{tab:holistic}) \cite[p.~541]{gentner1993}. Real analogies were lost in retrieval, since the holistic re-ranker rated the 2 TAs lost at stage 1 as sound (5 and 4).

Therefore, in this setup (one embedding model, one LLM and 10 synthetic targets), the research question gets two qualified answers. First, embedding retrieval does reproduce the human surface bias: stage 1 ranks the MA above the TA in all 10 targets, and it loses 2 out of 10 true analogies before the structural check. Second, the LLM stage recovers most analogies that reach it, but none that were lost in stage 1; the TA reaches the analyst's list in 7 out of 10 targets. The second build gave similar counts: TA above MA in 6 out of 8 targets, with the TA in the top 7 in all 8 (Appendix~\ref{app:platforms}). Section~\ref{sec:limits} discusses how individual ranks changed.

\section{Discussion}
\label{sec:discussion}

\subsection{Interpreting the Results}
\label{sec:interpret}

The two stages together mirror the human dissociation: retrieval happens primarily by surface elements, but cases are judged by structure. MAC/FAC's output kept people's retrieval order \cite[p.~559]{gentner1993}, while the output of this pipeline mostly follows their soundness order \cite[p.~541]{gentner1993}, which can be preferable in intelligence analysis. The difference is that MAC/FAC's second stage gets few candidates (mostly surface matches) and picks only from those. Here, stage 2 gets 20 results, which usually include the TA, and steps are compared with names removed, so superficial similarities cannot boost a report. One weakness is shared with MAC/FAC: the second stage can only pick from what the first one passes on \cite[p.~559]{gentner1993}. The 2 TAs lost at stage 1 were real analogies, so retrieval is the bottleneck.

If the holistic re-ranker also ranks like people, the value of extracting steps needs explaining. Steps model the MO's building blocks (Section~\ref{sec:pipeline}), and they separate two things that a holistic rating mixes: same method and same people. The holistic re-ranker evaluates whether one report can predict the other \cite[p.~540]{gentner1993}, and a report on the same people passes that test, even when the crime is different. For the illegal gold mining target (Table~\ref{tab:ranks}), for example, it gave 5 both to a report on lobster poachers who follow the same steps (invade, extract, fake the origin, sell) and to a report where the same financier and pilot hold workers by debt. The step score matched all steps for the poachers and none for the debt report. The step score thus answers one question, whether two events followed the same actions; whether two reports belong to the same case requires a different check.

\subsection{Implications for Cognitive Science}
\label{sec:implications}

The LLM occasionally read a change of setting or scale as a change of method. The holistic re-ranker, for example, rated three same-step pairs as 1: phone scams versus fake officials visiting victims, a bank robbery versus a river theft, and a two-man robbery versus a 20-man heist (the same plan, in the author's judgment). The step-based re-ranker made only the first mistake (the second went unscored). In Gentner's terms, place, channel and gang size are closer to attributes, which her mapping rule ignores \cite[p.~209]{gentner1989}. Analysts \emph{adapt} a known method to a new setting, the last stage of analogy \cite[p.~80]{thagard2005}, which the pipeline leaves to them. A re-ranker that rejects a new setting removes exactly the cases they could adapt.

Surface matches are still important: they can often be the evidence themselves, or lead to related reports where a full MO is not present. MAC/FAC accepts surface-heavy matches on purpose as well (``mundane matches are often reasonable guides to action'' \cite[p.~160]{forbus1995}). In the bank robbery target, the gang uses a stolen white cargo van, and a CCTV camera catches only part of its plate. One probe reports that van being stolen by armed men; another shows the same van dropping off a man who films a police station. Put together, the three reports paint a complete picture (stolen, used to scout, used in the heist). Stage 2 matched only 1 of 6 steps for each probe and cut the van theft from the analyst's list. Ranking by structure alone can hide connecting evidence (here, where the gang got the van).

\subsection{Real-World Use}
\label{sec:use}

In concrete applications, the pipeline could serve as a memory aid within a distributed cognition system: the archive stores cases, the pipeline proposes and explains connections, and the analyst decides \cite{hutchins1995}. The experiment shows that embedding search alone would mirror the human surface bias without warning: if stage 1 picked the top 7, the TA would reach the analyst in only 3 of 10 targets, versus 7 of 10 with stage 2. The same risk exists in RAG systems, in which LLMs generate responses from the passages that a search returns: if the analogous case is not retrieved, the response will be written without it, and nothing will flag the omission. Matched steps could be displayed to explain each suggestion, so the analyst checks the match instead of trusting a score. Heuer makes the same point about comparison: it should ``suggest hypotheses and \ldots{} highlight differences, not \ldots{} draw conclusions'' \cite[p.~40]{heuer1999}.

\section{Limitations}
\label{sec:limits}

The corpus is not completely realistic, since each report was written from an outline that already listed its MO as a set of steps. Stage 2 then asks the LLM to find steps, so it is looking for something that was intentionally there, in the same shape, to allow checking. In real reports, however, the method is usually spread over the text, mixed with other crimes, or only partially included. The design also creates a cleaner split than real life: each TA shares no names with its target, and each MA was built to share surface details. The results therefore show what the pipeline can do under controlled conditions, on a 10-target set. Testing real targets against an intelligence database should come next.

Stage 2 scoring has three gaps. First, part of the TA's win is built in: stage 2 removes the entities (names, places) an MA shares with its target, and the MA was designed to share only a few steps (Sections~\ref{sec:control} and~\ref{sec:interpret}). Second, the score counts matched steps like items on a list, ignoring how they connect (e.g., ``this drug sale \emph{pays} for weapons''; Section~\ref{sec:pipeline}), whereas Gentner's \emph{systematicity principle} says that people prefer analogies where the matched relations connect into one system, in lieu of isolated matching facts \cite[p.~201]{gentner1989}. Third, step B was occasionally too permissive: same role name, different action. In the cyber fraud target, for example, it matched the MA's insider, who approves fake refund claims, with the target's insider, who supplies victim data. This, together with the mistake on phone scams versus visits (Section~\ref{sec:implications}), explains the MA's one win in Section~\ref{sec:results}. The author checked these answers on only 3 targets, so the same error could exist in others.

Finally, the single rankings have proven to be brittle, despite the counts holding (Section~\ref{sec:results}). In stage 1, 6 of 10 TAs made or missed the top 20 by less than 0.02 (Fig.~\ref{fig:stage1-scores}), so even a small variation could change which ones make the cut. At that stage, long reports also generate more passages, and thus have more chances of scoring high. In stage 2, a second build of the same LLM matched steps more loosely and changed the LS, TA and MA order in 6 of 10 targets. The conclusions therefore rest on counts over 10 targets, not on single rankings, and a production implementation of the tool would require a fixed build (Section~\ref{sec:pipeline}).

\section{Conclusion and Future Work}
\label{sec:conclusion}

The experiment answers both parts of the research question. First, embedding search did reproduce the human surface bias: MAs outscored TAs in all 10 targets, and 2 of 10 TAs never reached the LLM. Second, the step-based re-ranker recovered most analogies that reached it (Section~\ref{sec:results}). Like humans, the system retrieves by surface and judges by structure. Retrieval, therefore, is the main bottleneck, since an analogy lost at the surface filter will not be recovered at the structural stage.

The contributions are an on-premise pipeline suited to confidential data, whose steps separate method from identity (Section~\ref{sec:interpret}); the crime taxonomy; and the corpus design, whose planted matches can test other retrieval systems for the same bias; the crime taxonomy and one full sample set are included (Appendix~\ref{app:data}).

Future work could follow three directions. \emph{Method-aware retrieval} would extract and index MO steps when a report is added to the archive, so stage 1 can retrieve by method and wording. \emph{Hybrid search} would allow matches by exact identifiers (phones, plates, partial numbers) that embedding search misses, like the tail number probe (Section~\ref{sec:results}). A \emph{trained re-ranker} would fine-tune a small model on planted pairs as a fixed stage 2, after more iterations on real targets and a larger corpus.

\section*{Acknowledgements}

An earlier version of this work was the author's term project in Georgia Tech's graduate course in Cognitive Science (CS 6795).

\section*{AI Usage Statement}

Claude (Anthropic) was used in the course of this research: it turned the author's crime taxonomy into report outlines, which the author reviewed, and generated the synthetic corpus from them; it wrote the pipeline code, ran the experiments, generated the figures and tables, and assisted in the analysis of the results. It was also used to adapt the author's course report into a draft in arXiv format, which the author then reviewed and edited, and to draft a first version of Section~\ref{sec:related}, which the author rewrote. It also assisted with the literature search, the reviews and the citation checks. 

The concept, the research question, the design and the conclusions are the author's own. The author edited and reviewed the full text, verified every citation against its source, and takes responsibility for all of its contents.

\clearpage
\appendix

\section{Data Availability}
\label{app:data}

The example in Section~\ref{sec:corpus} (a complete set from the corpus) is included with this article as an ancillary file (\texttt{anc/sample-reports.txt}): a target report with its three planted matches. The crime taxonomy is included in an edited version (\texttt{anc/crime-taxonomy.txt}), with the names of real companies removed. The remaining portion of the corpus has been kept back as a precaution, because some of the reports are realistic enough to pass for real data. The accompanying code is excluded from this version.

All cases, people, companies and events in this corpus are fictional and created for academic purposes. Real places and organizations appear only in fictional roles to provide a background setting.

\section{Technical Details}
\label{app:tech}
\renewcommand{\thefigure}{B\arabic{figure}}
\renewcommand{\thetable}{B\arabic{table}}
\renewcommand{\theHfigure}{B\arabic{figure}}
\renewcommand{\theHtable}{B\arabic{table}}
\setcounter{figure}{0}
\setcounter{table}{0}

\subsection{Corpus}
\label{app:corpus}

The corpus has 100 reports: 10 targets, 30 planted matches (one LS, TA and MA per target), 5 probes and 55 distractors (21 of them share names or companies with a target). Each report was generated by Claude Sonnet 5.5 in one call, from a YAML outline (surface details and MO steps) drafted by Claude from the author's crime taxonomy, case designs and entity relationships, and reviewed by the author. Matches are within $\pm$20\% of their target's length. Automatic checks (names, identifiers, dates, length, currency, prompt leaks) pass for 96 reports; the other 4 warn only on correct date conversions, accepted by hand. The author read three complete sets.

\subsection{Corpus Rules}
\label{app:rules}

People and companies are fictional; places and organizations are real, except three fictional towns. Money is given as the equivalent in USD, license plates follow a fictional pattern, and people with the same name carry data that tells them apart. After generation, two details were made generic as a precaution: a real profiling system named in two reports was replaced by a fictional one, and districts with real religious sites were reduced to the city name. All checks and stage 1 were rerun after these edits.

\subsection{Blinding}
\label{app:blinding}

The models see only the report text, with neutral document numbers, and step lists renamed (A1, B1, \dots). Labels stay in the index file used for scoring.

\subsection{Pipeline and Platforms}
\label{app:platforms}

\textbf{Stage 1} uses \texttt{snowflake-arctic-embed:335m} through Ollama (1024 dimensions), passages of up to 450 tokens (split at paragraph breaks), a retrieval prefix on the target side only, and exact cosine similarity. The report score is its best passage, and the top 20 pass on.

\textbf{Stage 2} uses Qwen3.8 27B (\texttt{qwen3.8:27b-mlx}, 4-bit NVFP4 quantization) through Ollama on an Apple M5 (48 GB), with temperature 0, a fixed seed, and up to 10 tries per call when the output fails the format check.

\textbf{Holistic control.} The same model reads both full reports, names included, and rates soundness from 1 to 5 following the instructions of \cite[p.~540]{gentner1993}. It rates the same 20 candidates per target as stage 2, plus the 2 TAs and 1 probe lost at stage 1, so the TA mean covers all 10 targets. The prompt was frozen after a one-target pilot.

\textbf{Second build.} \texttt{qwen3.8:27b-mtp-q4\_K\_M} is the same model compressed with a different quantization method (4-bit Q4\_K\_M), run with the same prompts and settings. It gave TA above MA in 6 of 8 targets, all 8 TAs in the top 7, and a different LS, TA and MA order in 6 of 10 targets.

\subsection{Stage 2 Scoring}
\label{app:scoring}

\begin{itemize}
\item Step A: the LLM describes each report alone, as 3--6 MO steps in generic words (police actions left out).
\item Step B: for each target step, the LLM selects the candidate step that does the same job (same part of the scheme, same action), or ``none''. One candidate step may answer several target steps.
\item Score = matched target steps $\div$ target steps, computed by the script, not the LLM.
\item Ties at the top 7 cut are broken by the stage 1 score; a tie that remains is left out.
\end{itemize}

\subsection{Evaluation Metrics}
\label{app:metrics}

All metrics are measured against the planted answers, per target:
\begin{itemize}
\item Rank of each planted type (LS, TA, MA) at stage 1 and stage 2.
\item TA survival: in the top 20 after stage 1, and in the top 7 after stage 2.
\item Probes: rank at each stage.
\item Holistic control: mean rating per planted type; targets where the TA is rated above the MA.
\end{itemize}

\subsection{Additional Figures and Table}
\label{app:figures}

\begin{figure}[H]
\centering
\includegraphics[width=\textwidth]{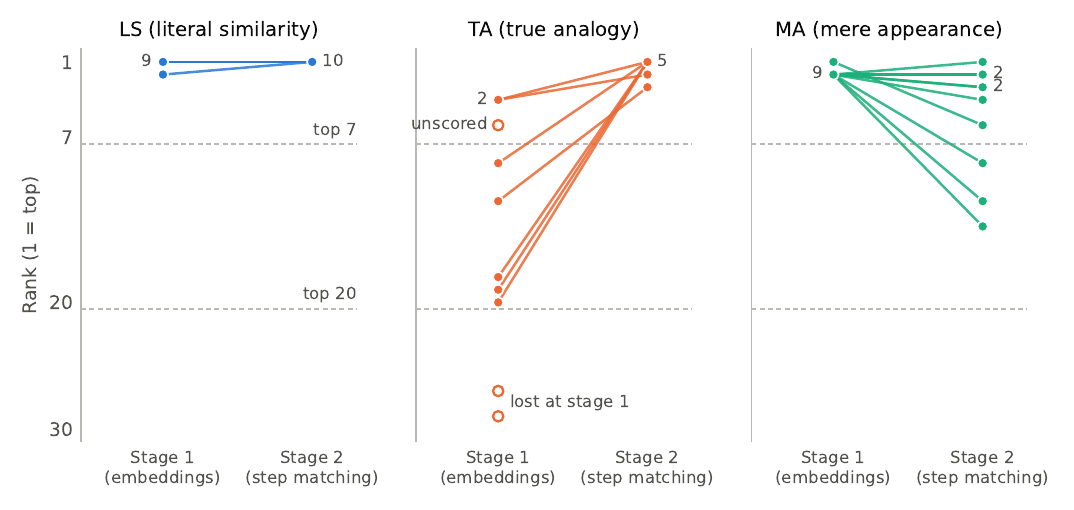}
\caption{Rank shift per planted type, one panel each. A number beside a point = how many targets share that rank. Dashed lines = the top 20 and top 7 cuts.}
\label{fig:rankshift-panels}
\end{figure}

\begin{figure}[H]
\centering
\includegraphics[width=0.63\textwidth]{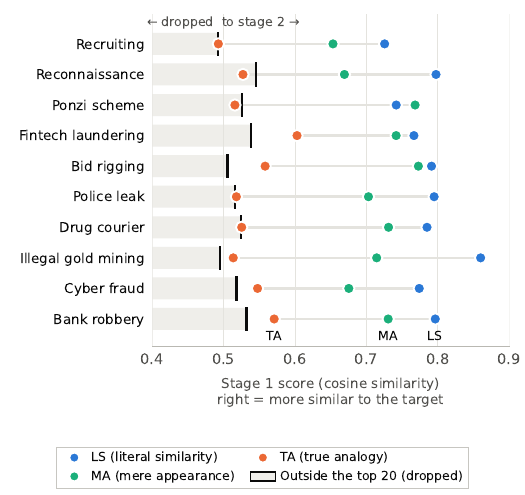}
\caption{Stage 1 score of each planted match per target report (cosine similarity of its best-matching passage). Gray zone indicates those matches that missed the top 20 cut. Its edge differs per target because it falls between the 20th and 21st scores. MA outscores TA in all 10 targets; every TA lies within 0.07 of the edge.}
\label{fig:stage1-scores}
\end{figure}

\begin{table}[H]
\centering
\caption{Stage 1 robustness check: rank by best passage / by mean passage score (out of 99).}
\label{tab:meanbest}
\small
\begin{tabular}{l c c c c}
\toprule
Target report (crime) & LS & TA & MA & Probes \\
\midrule
Recruiting (terrorism) & 1 / 1 & 19 / 29 & 2 / 2 & 6 / 4 \\
Reconnaissance (terrorism) & 1 / 1 & 27 / 29 & 2 / 2 & \\
Ponzi scheme & 2 / 1 & 29 / 35 & 1 / 2 & \\
Fintech laundering & 1 / 1 & 4 / 13 & 2 / 2 & \\
Bid rigging & 1 / 1 & 4 / 4 & 2 / 2 & \\
Police leak & 1 / 1 & 18 / 30 & 2 / 2 & \\
Drug courier & 1 / 1 & 20 / 56 & 2 / 3 & 6 / 7 \\
Illegal gold mining & 1 / 1 & 9 / 5 & 2 / 3 & 27 / 20 \\
Cyber fraud & 1 / 1 & 12 / 20 & 2 / 2 & \\
Bank robbery & 1 / 1 & 6 / 9 & 2 / 2 & 3 / 12; 8 / 3 \\
\midrule
MA above TA & \multicolumn{4}{l}{10 of 10 (best) / 10 of 10 (mean)} \\
TA in the top 20 & \multicolumn{4}{l}{8 of 10 (best) / 5 of 10 (mean)} \\
\bottomrule
\end{tabular}
\end{table}

\end{document}